\documentclass[10pt,aps,prl,twocolumn,superscriptaddress]{revtex4-2}
\usepackage{amsmath}
\usepackage{amssymb}
\usepackage{amsfonts}
\usepackage{amsthm}
\usepackage{mathtools}
\usepackage{bbm}
\usepackage{mathptmx}
\usepackage{bm}
\usepackage{graphicx}
\usepackage{dcolumn}
\usepackage{booktabs}
\usepackage[dvipsnames]{xcolor}
\usepackage{enumerate}
\usepackage{tikz}
\usepackage{comment}
\usepackage{multirow}
\usepackage[colorinlistoftodos]{todonotes}
\usepackage{physics}
\usepackage{hyperref}

\hypersetup{
    breaklinks=true,
    colorlinks=true,
    linkcolor=blue,
    citecolor=blue,
    urlcolor=blue
}

\theoremstyle{definition}

\renewcommand\vec{\boldsymbol}

\def\x{{\vec{x}}}

\def\d{{\mathrm{d}}}

\def\u{{\vec{u}}}

\def\i{{\mathrm{i}}}
\def\JJ{$J_1$-$J_2$ }

\begin{document}
\title{Exact Constraints on Frustrated Quantum Magnets from Reflection Positivity}
\author{Yunchao Zhang}
\email{yunchaoz@cornell.edu}
\affiliation{Department of Physics, Cornell University, Ithaca, New York 14853, USA}
\author{Nisarga Paul}
\email{npaul@caltech.edu}
\affiliation{Department of Physics and Institute for Quantum Information and Matter,
California Institute of Technology, Pasadena, California 91125, USA}
\begin{abstract}
Despite decades of study, the square-lattice spin-$1/2$ $J_1$-$J_2$ Heisenberg antiferromagnet continues to defy definitive understanding. Here, we use reflection positivity to uncover exact microscopic constraints on this model, valid at all temperatures and system sizes throughout the regime $0\leq J_2/J_1\leq 1/2$. Rigorous consequences include momentum-space monotonicity of spin and valence-bond structure factors, analyticity of the spin structure factor at generic momenta, and the strict exclusion of stripe magnetic and staggered valence-bond order. Under standard physical assumptions, reflection positivity also imposes new selection rules on scaling operators and conserved currents in infrared theories, complementing techniques such as 't Hooft anomaly matching. These rules obstruct both the conventional $U(1)$ and gapless $\mathbb Z_2$ Dirac spin liquids, while deconfined quantum criticality remains compatible with our constraints. Our approach is also of interest for other spin systems. More broadly, our results reveal the power of reflection positivity to constrain frustrated quantum matter across length scales, from microscopic correlations to emergent quantum field theories.
\end{abstract}

\maketitle

\paragraph*{\textbf{Introduction}.} The possibility of realizing a quantum spin liquid on the square lattice has attracted considerable interest since the discovery of high-temperature superconductivity~\cite{Anderson1987,BaskaranZouAnderson1987,KivelsonRokhsarSethna1987,BaskaranAnderson1988,AffleckMarston1988,LiangDoucotAnderson1988,RokhsarKivelson1988,LeeNagaosaWen2006}. Although the nearest-neighbor square-lattice spin-$1/2$ Heisenberg antiferromagnet exhibits N\'eel order, early studies suggested a competing next-nearest-neighbor exchange could drive the system into a quantum-disordered phase~\cite{chadha2026establishing,DagottoMoreo1989,GelfandSinghHuse1989,ReadSachdev1991,SchulzZimanPoilblanc1996}. The resulting \JJ model has since become one of the paradigmatic models in the study of frustrated quantum magnetism. \par 

Remarkably, despite nearly four decades of study, the nature of its ground state remains a subject of debate~\cite{JiangYaoBalents2012,Hu2013,WangGuVerstraeteWen2016,HaghshenasSheng2018,WangSandvik2018,FerrariBecca2020,HasikPoilblancBecca2021,NomuraImada2021,Liu2022,QianQin2024,JinTuZhang2025,ZhangHaegemanHe2026,liu_prx_2022}. Along the way, research on frustrated magnetism on the square lattice has uncovered an abundance of rich physical phenomena. The competition between N\'eel (at small $J_2/J_1$) and VBS order (at larger $J_2/J_1$) motivated the development of the theory of deconfined quantum criticality~\cite{Senthil2004Science,Senthil2004PRB,senthil2024deconfined}. Subsequent numerical studies suggested that the two ordered phases might instead be separated by a spin liquid phase just below $J_2/J_1=1/2$, initially thought to be gapped~\cite{JiangYaoBalents2012} and later argued to be gapless~\cite{Hu2013,WangSandvik2018,NomuraImada2021,Liu2022}. While a square-lattice $U(1)$ Dirac spin liquid is believed to be unstable~\cite{Alicea2008,Song2019,Song2020}, and a gapless $\mathbb{Z}_2$ Dirac spin liquid has been proposed as a viable alternative~\cite{Hu2013,shackleton_jhep_2022,JinTuZhang2025}, the existence of this gapless region remains unsettled~\cite{WangGuVerstraeteWen2016,HaghshenasSheng2018,QianQin2024}.
Meanwhile, the \JJ model also serves as a whetstone for modern numerical methods~\cite{ChooNeupertCarleo2019,Westerhout2020,SzaboCastelnovo2020,hasik2020investigation,RothSzaboMacDonald2023,ChenHeyl2024}.\par 

In this work, we derive exact analytical constraints on the ground-state and finite-temperature phases of the square-lattice $J_1$-$J_2$ model for $0\leq J_2/J_1\leq 1/2$ using \textit{reflection positivity}.
Although reflection positivity in this model has long been recognized~\cite{Tomboulis1992,LiebSchupp1999,Wojtkiewicz2005}, its implications have remained largely unexplored. 
We show that reflection positivity not only imposes stringent constraints on correlation functions but also restricts the possible infrared theories that can emerge from this model; remarkably, under standard physical assumptions, we can rule out a conventional $U(1)$ Dirac spin liquid, a gapless $\mathbb{Z}_2$ Dirac spin liquid, or a spinon Fermi surface in the parameter regime $0\leq J_2/J_1\leq 1/2$. This lends evidence to the possibility that there is no intermediate gapless spin liquid regime in the \JJ model. By adiabaticity, these obstructions persist under weak perturbations, such as the addition of small \(J_3\) and higher-order couplings, provided no intervening phase transition occurs.
Our work thus takes significant new steps towards resolving the phase diagram of the \JJ model. It further reveals reflection positivity as a rare tool offering valuable insights into both microscopic correlators and emergent field theories for frustrated quantum magnets.
\par

\begin{figure}[t]
\centering
\definecolor{nblue}{RGB}{49,104,173}%
\begin{tikzpicture}[scale=0.900,font=\small,line width=.5pt,
    mirror/.style={black!65,dash pattern=on 3pt off 2pt},
    spin/.style={nblue,line width=2.4pt,-stealth}]
  \draw[black!80] (-1,-1) grid (2,2);
  \draw[black!80] (-1,1)--(0,2) (-1,2)--(0,1);
  \draw[mirror] (.5,-1.3)--(.5,2.25) (-1.3,.5)--(2.3,.5);
  \foreach \x in {-1,...,2} \foreach \y in {-1,...,2}
    \fill[black!80] (\x,\y) circle (1.87pt);
  \node[above] at (-.5,1.95) {\footnotesize $J_1$};
  \node[fill=white,inner sep=.8pt] at (-.5,1.5) {\footnotesize $J_2$};
  \node[anchor=base,inner sep=1pt] at (.5,-1.75) {$\Theta_x$};
  \node[left=-1pt] at (-1.3,.5) {$\Theta_y$};
  \node at (-1.85,2.1) {(a)};
  \begin{scope}[shift={(4.4,.4)},scale=.8]
    \foreach \x in {-1,1}
      \draw[nblue,fill=nblue!12,rounded corners=4pt] (\x-.32,-.4) rectangle (\x+1.32,.4);
    \draw[black!80] (-1,0) grid (2,2);
    \draw[mirror] (.5,-.3)--(.5,2.3);
    \foreach \x in {-1,...,2} \foreach \y in {0,1,2}
      \fill[black!80] (\x,\y) circle (2.33pt);
    \foreach \x/\d in {-1/1,0/-1,1/1,2/-1}
      \draw[spin] (\x,-.3*\d)--(\x,.3*\d);
    \node[below] at (-.5,-.4) {$A$};
    \node[below] at (1.5,-.4) {$\Theta_x(A)$};
  \end{scope}
  \begin{scope}[shift={(4.3,0)}]
    \node at (-1.65,2.1) {(b)};
    \node at (0,-.78) {$\langle A\Theta_x(A)\rangle_\beta\geq 0$};
    \draw[black!80,-stealth] (-1,-1.25)--(2.3,-1.25);
    \draw[nblue,line width=2.4pt] (-1,-1.25)--(1,-1.25);
    \fill[nblue] (-1,-1.25) circle (2.89pt) (1,-1.25) circle (2.89pt);
    \foreach \x/\t in {-1/0,1/{1/2},2.1/{J_2/J_1}}
      \node[anchor=base,inner sep=1pt] at (\x,-1.75) {$\t$};
  \end{scope}
\end{tikzpicture}
\vspace{-4pt}
\caption{\textit{\textbf{Constraints from reflection positivity (RP).}} (a) The square-lattice \JJ model. The operators $\Theta_{x,y}=R_{x,y}\mathcal{T}$ combine reflection $R_{x,y}$ across a plane (dashed) and time-reversal $\mathcal{T}$. (b) Schematic of action of $\Theta_x$. RP holds for $0\leq J_2/J_1\leq 1/2$: $\langle A\Theta_x(A)\rangle_\beta\geq 0$ for every $A$ on the left half lattice (analogous for $\Theta_y$).}
\label{fig:reflection}
\end{figure}
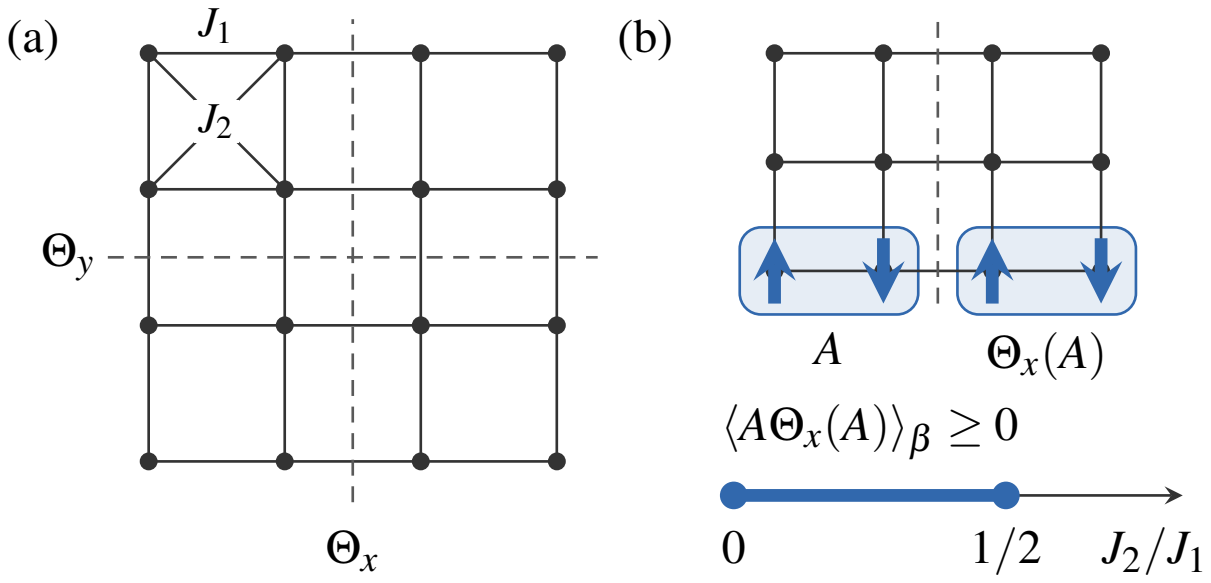

\paragraph*{\textbf{Reflection positivity}.} 
Though aspects of the following generalize to other models, we specialize to the spin-$1/2$ \JJ model on the square lattice, described by
\begin{equation}
H=J_1\sum_{\langle \vec r\vec r'\rangle}\vec{S}_{\vec r}\cdot\vec{S}_{\vec r'}
+J_2\sum_{\langle\langle \vec r\vec r'\rangle\rangle}\vec{S}_{\vec r}\cdot\vec{S}_{\vec r'}
\label{eq:H}
\end{equation}
where $J_1, J_2 \geq 0$ are nearest- and next-nearest-neighbor antiferromagnetic exchanges, respectively. We set the lattice constant to $1$. Consider the bond-centered reflections $R_x:(x,y)\mapsto(1-x,y)$ and $R_y:(x,y)\mapsto(x,1-y)$, each dividing the lattice into two halves [Fig.~\ref{fig:reflection}]. We define $\Theta_x$ and $\Theta_y$ as the corresponding reflections composed with time reversal, i.e., antilinear operations satisfying $\Theta_\alpha(\vec{S}_{\vec r})=-\vec{S}_{R_\alpha(\vec r)}$.\par

From here on, considering $\Theta_x$ without loss of generality, we decompose the Hamiltonian as
\begin{equation}
\label{eq:Hsplit}
H=H_{\mathrm{L}}+H_{\mathrm{R}}+H_{\mathrm{LR}},
\end{equation}
where $H_{\mathrm{L}}$ and $H_{\mathrm{R}}$ contain the interactions within the two halves and $H_{\mathrm{LR}}$ contains the interactions crossing the reflection plane at $x=1/2$. By construction, $H_{\mathrm{R}}=\Theta_x(H_L)$. Introducing the total spin of vertical neighbors, $\vec{T}_{x,y}=\vec{S}_{x,y}+\vec{S}_{x,y+1}$, we may regroup the LR terms as 
\begin{equation}    H_{\mathrm{LR}}=\sum_y\left[(J_1-2J_2)\vec{S}_{0,y}\cdot\vec{S}_{1,y}
+J_2\vec{T}_{0,y}\cdot\vec{T}_{1,y}\right].
\label{eq:crossing}
\end{equation}
Using $\vec{S}_{1,y}=-\Theta_x(\vec{S}_{0,y})$ and $\vec{T}_{1,y}=-\Theta_x(\vec{T}_{0,y})$, Eq.~\eqref{eq:crossing} can be expressed in the form
\begin{equation}
H_{\mathrm{LR}}=-\sum_{\vec r,\vec r'\in R} c_{\vec r\vec r'} C_{\vec r}\Theta_x(C_{\vec r'})
\label{eq:decomp}
\end{equation}
for independent local operators $C_{\vec r}$ and coefficients $c_{\vec r\vec r'}$. We assume a periodic $L\times L$ lattice  ($L\geq4$), so $H_{\mathrm{LR}}$ comprises two disjoint pieces, near $x=1/2$ and $x=L/2+1/2$. Reflection positivity (RP)~\cite{DysonLiebSimon1978,FrohlichIsraelLiebSimon1978,jaffe_comm_2016} is the constraint that for an operator $A$ supported on half of the lattice, 
\begin{equation}
    \left\langle A \Theta_\alpha(A)\right\rangle_{\beta}\geq0,
    \label{eq:RP}
\end{equation}
where $\alpha=x,y$ and $\langle A\rangle_\beta \coloneqq \Tr(e^{-\beta H}A)/\Tr(e^{-\beta H})$. A reflection-invariant Hamiltonian, decomposed as Eq.~\eqref{eq:Hsplit}, is reflection positive for all $\beta$ when $H_{\mathrm{LR}}$ can be written as Eq.~\eqref{eq:decomp} with $c\succeq0$ (\cite[Theorem~5.2]{jaffe_comm_2016}; see End Matter). Defining $g= J_2/J_1$, RP thus holds in the \JJ model for $0\leq g\leq 1/2$, when all coefficients in Eq.~\eqref{eq:crossing} are nonnegative~\cite{Tomboulis1992,LiebSchupp1999,Wojtkiewicz2005}.
\par 

\paragraph*{\textbf{Microscopic constraints}.} We first examine the consequences of RP for two-point correlation functions. Consider a local Hermitian
operator $O_{\vec r}$, supported entirely within a single column away from $x=1/2$, satisfying
$\Theta_x(O_{x,y})=\eta O_{1-x,y}$ with $\eta=\pm1$.
Define $O_x(q_y)=L^{-1/2}\sum_y e^{\i q_y y}O_{x,y}$ and $O(\vec q)=L^{-1/2}\sum_x e^{\i q_x x}O_x(q_y)$, with $\vec q = (q_x,q_y)$. We define a structure factor $S_O(\vec q)=\langle O^\dagger(\vec q)O(\vec q)\rangle_\beta$.
For two momenta $0\leq q_x<q_x'\leq\pi$ and a suitably constructed operator $A_O$ (see End Matter), we find 
\begin{equation}
\eta\langle A_O\Theta_x(A_O)\rangle_\beta
=\frac{S_O(q_x,q_y)-S_O(q_x',q_y)}
{\cos q_x-\cos q_x'}.
\label{eq:momentumdifference}
\end{equation}
Since $\cos q_x'<\cos q_x$, RP for $A_O$ implies 
\begin{equation}
    \eta[S_O(q_x,q_y)-S_O(q_x',q_y)]\geq 0.
\label{eq:momentumordering}
\end{equation}
Thus, the structure factor is monotonic in $q_x$, in a direction set by $\eta=\pm 1$. 
Eq.~\eqref{eq:momentumordering} is exact for all (even) system sizes and all $\beta$; in particular, it can rule out certain types of order for the ground state quantum phase.

To see this, let us apply Eq.~\eqref{eq:momentumordering} and its $\Theta_y$ analog to the spin structure factor $S_\mathrm{spin}(\vec q)= \langle \vec S (\vec q)   \cdot \vec S(\vec q)\rangle_\beta$. Since each $S^a_{\vec r}$ has $\eta=-1$ under both $\Theta_x$ and $\Theta_y$, we obtain simply
\begin{equation}
S_\mathrm{spin}(\vec q)\leq S_\mathrm{spin}(\vec q')
\label{eq:spinmonotonicity}
\end{equation}
for $0\leq q_\alpha\leq q_\alpha'\leq\pi$ ($\alpha=x,y$). Hence $(\pi,\pi)$ is a global maximum of the spin
structure factor for $0\leq g\leq 1/2$ in the \JJ model, regardless of whether N\'eel
order is present. Moreover, $S_{\mathrm{spin}}(\vec q)$ is
nondecreasing in each coordinate on
$[0,\pi]$.

\begin{figure}[t]
\centering
\definecolor{nblue}{RGB}{49,104,173}\definecolor{nred}{RGB}{214,39,40}\definecolor{ngreen}{RGB}{34,139,34}\definecolor{norange}{RGB}{226,128,38}%
\definecolor{sfA}{RGB}{8,48,107}\definecolor{sfB}{RGB}{33,113,181}\definecolor{sfC}{RGB}{107,174,214}%
\definecolor{sfD}{RGB}{198,219,239}\definecolor{sfE}{RGB}{247,251,255}%
\pgfdeclareradialshading{sfspin}{\pgfpoint{0bp}{0bp}}{color(0bp)=(sfA); color(5.5bp)=(sfB);
  color(12.5bp)=(sfC); color(19bp)=(sfD); color(25bp)=(sfE); color(50bp)=(sfE)}%
\pgfdeclarehorizontalshading{sfbond}{100bp}{color(0bp)=(sfB); color(25bp)=(sfB); color(41bp)=(sfC);
  color(58bp)=(sfD); color(75bp)=(sfE); color(100bp)=(sfE)}%
\begin{tikzpicture}[font=\small,
    dimer/.style={nblue,line width=2.2pt,line cap=round},
    spin/.style={nblue,line width=.85pt,-stealth},
    cross/.style={line width=1.3pt,line cap=round}]
  \begin{scope}
    \clip (0,0) rectangle (1.65,1.65);
    \shade[shading=sfspin] (1.65,1.65) circle (2.37);
  \end{scope}
  \shade[shading=sfbond] (2,0) rectangle (3.65,1.65);
  \draw (2,0) rectangle (3.65,1.65);
  \draw[norange,line width=1pt,dash pattern=on 3pt off 2pt] (0,0) rectangle (1.65,1.65);
  \foreach \t in {0,1.65} \draw (\t,0)--(\t,-.07) (2+\t,0)--(2+\t,-.07) (0,\t)--(-.07,\t);
  \foreach \u/\lab in {0/0,.825/q_x,1.65/\pi,2/0,2.825/q_x,3.65/\pi} \node[anchor=base] at (\u,-.38) {$\lab$};
  \foreach \u/\lab in {0/0,.825/q_y,1.65/\pi} \node[anchor=east] at (-.08,\u) {$\lab$};
  \draw[ngreen,line width=1pt,-stealth] (.25,.25)--(.99,.25);
  \draw[ngreen,line width=1pt,-stealth] (.25,.25)--(.25,.99);
  \draw[ngreen,line width=1pt,-stealth] (3.3,.25)--(2.56,.25);
  \foreach \u/\lab in {.825/spin,2.825/bond} \node[anchor=base] at (\u,1.85) {$S_{\mathrm{\lab}}(\vec q)$};
  \node[anchor=base] at (-.55,1.85) {(a)};
  \begin{scope}[shift={(4.5,0)}]
    \foreach \off/\yo in {0/1.5,1.95/1.5,0/.06,1.95/.06}{\begin{scope}[shift={(\off,\yo)}]
      \draw[black!22] (-.125,-.125) grid[step=.25] (.875,.875);\end{scope}}
    \foreach \sx in {0,...,3} \foreach \sy in {0,...,3}{
      \pgfmathsetmacro\sd{1-2*mod(\sx+\sy,2)}
      \draw[spin] (.25*\sx,1.5+.25*\sy-.08*\sd)--++(0,.16*\sd);
      \pgfmathsetmacro\sd{1-2*mod(\sx,2)}
      \draw[spin] (1.95+.25*\sx,1.5+.25*\sy-.08*\sd)--++(0,.16*\sd);
      \fill[black!80] (.25*\sx,.06+.25*\sy) circle (1pt) (1.95+.25*\sx,.06+.25*\sy) circle (1pt);}
    \foreach \sx in {0,...,3} \draw[dimer] (.25*\sx,.06)--++(0,.25) (.25*\sx,.56)--++(0,.25);
    \foreach \sx in {0,2} \draw[dimer] (1.95+.25*\sx,.06)--++(0,.25) (1.95+.25*\sx,.56)--++(0,.25);
    \foreach \sx in {1,3} \draw[dimer] (1.95+.25*\sx,.31)--++(0,.25);
    \foreach \yo in {.06,1.5} \foreach \c/\w in {white/3.2pt,nred/1.3pt}
      \draw[cross,\c,line width=\w] (2.68,\yo+.23)--(2.98,\yo+.53) (2.68,\yo+.53)--(2.98,\yo+.23);
    \foreach \u/\yo/\lab in {.375/1.1/N\'eel,2.325/1.1/stripe,.375/-.34/columnar VBS,2.325/-.34/staggered VBS}
      \node[anchor=base,font=\footnotesize] at (\u,\yo) {\lab};
    \node[anchor=base] at (-.42,1.85) {(b)};
  \end{scope}
\end{tikzpicture}
\vspace{-4pt}
\caption{\textbf{\textit{Momentum-space monotonicity and excluded orders.}} (a) Schematic $S_\mathrm{spin}(\vec q)$ and $S_\mathrm{bond}(\vec q)$ (see text). RP makes both nondecreasing along the arrows, and $S_\mathrm{spin}(\vec q)$ analytic away from $q_x,q_y\in\{0,\pi\}$ (dashed). (b) Monotonicity and structure factor sum rules exclude stripe and staggered VBS order (crossed), but not N\'eel or columnar VBS order.}
\label{fig:vbs}
\end{figure}
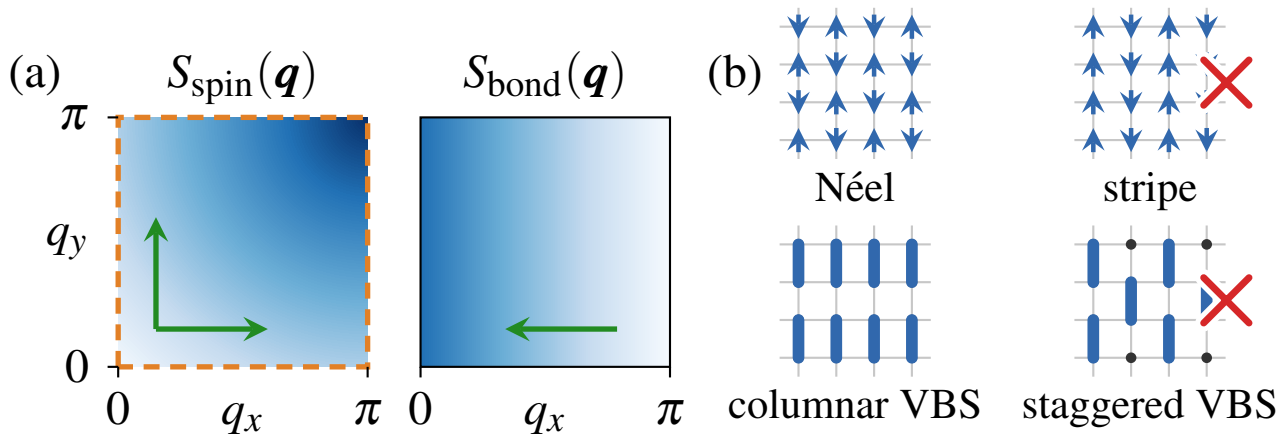

To connect to valence-bond solid (VBS) order, consider the vertical bond operator
$B_{x,y}=\vec S_{x,y}\cdot\vec S_{x,y+1}$
and its structure factor
$S_{\mathrm{bond}}(\vec q)
=\langle B^\dagger(\vec q)B(\vec q)\rangle_\beta$.
Since $\Theta_x(B_{x,y})=B_{1-x,y}$, $\eta=+1$ and Eq.~\eqref{eq:momentumordering}
implies $S_{\mathrm{bond}}(\vec q)$ decreases monotonically in $q_x\in[0,\pi]$ at fixed $q_y$.
Vertical columnar VBS order has a Bragg
peak at $\vec q=(0,\pi)$, whereas vertical staggered VBS
order has one at $(\pi,\pi)$ [Fig.~\ref{fig:vbs}]. The latter is in tension with Eq.~\eqref{eq:momentumordering}, and would imply a line of Bragg peaks along $(q_x,\pi)$. This is incompatible with a structure factor sum rule:
\begin{equation}
 S_\mathrm{bond}(\pi,\pi) L
\leq\sum_{q_x}S_\mathrm{bond}(q_x,\pi)
\leq\sum_{\vec q\neq 0}S_\mathrm{bond}(\vec q)
\leq\frac{L^2}{4},
\end{equation}
where the last inequality follows from Parseval's identity applied to $B_{x,y}+1/4$, which satisfies $(B_{x,y}+1/4)^2=1/4$ and has the same structure factor as $B_{x,y}$ at $\vec q\neq 0$. The same argument applies to horizontal bonds and $\Theta_y$. 
Defining staggered VBS order parameters $D_\alpha=L^{-2}\sum_{\vec r}(-1)^{x+y}\vec S_{x,y}\cdot\vec S_{(x,y)+\hat\alpha}$, we have $\langle D_{\alpha}^2\rangle_\beta=S_\mathrm{bond}(\pi,\pi)/L^2\leq 1/(4L)$, from which we obtain
\begin{equation}
\langle D_x^2+D_y^2\rangle_\beta\leq1/(2L).
\label{eq:staggeredVBS}
\end{equation}
Both order parameters $D_{\alpha}$ thus have vanishing variance in the thermodynamic limit, rigorously ruling out staggered VBS order at any temperature throughout $0\leq g \leq 1/2$. Staggered VBS order was previously proposed as a candidate zero-temperature phase below $g=1/2$~\cite{MetavitsiadisSellmannEggert2014}.

A similar argument constrains the possible magnetic ordering wavevectors of the model. Defining $\vec M(\vec q)=L^{-2}\sum_{\vec r}e^{\i\vec q\cdot\vec r}\vec S_{\vec r}$ and $|\vec M(\vec q)|^2:=\vec M(-\vec q)\cdot\vec M(\vec q)$, momentum-space monotonicity and a spin structure factor sum rule give (see End Matter)
\begin{equation}
\langle|\vec M(\vec q)|^2\rangle_\beta
\leq \prod_{\alpha=x,y}
\left(1+L(\pi-|q_\alpha|)/2\pi\right)^{-1}.
\label{eq:magneticbound}
\end{equation}
For any fixed $\vec q\neq(\pi,\pi)$, the right-hand side vanishes in the thermodynamic limit. Thus N\'eel order is the only magnetic long-range order compatible with RP, ruling out stripe order, incommensurate magnetic order, and helicoidal states considered e.g. in early numerical studies~\cite{DagottoMoreo1989}.

\par
RP also places restrictions on possible nonanalyticities in $S_{\mathrm{spin}}(\vec q)$. In the End Matter, we show that RP allows us to establish $S_\mathrm{spin}(\vec q)$ is analytic in the thermodynamic limit for
\begin{equation}
q_x,q_y\notin\pi\mathbb Z.
\label{eq:analyticregion}
\end{equation}
Thus, even in the absence of magnetic long-range order, RP places stringent constraints on spin correlations, ruling out cusps of the spin structure factor except on the lines $q_x,q_y\in\{0,\pi\}$. This provides a useful tool for constraining candidate gapless phases. For instance, this obstructs a generic spinon Fermi surface, assuming its characteristic $2k_F$ nonanalyticities appear in $S_{\mathrm{spin}}(\vec q)$.
\par

\paragraph*{\textbf{Constraints on physical infrared theories.}} A large number of low-energy theories have been proposed for the \JJ model, primarily near $g=1/2$. We now examine how RP constrains these theories. The key observation is that RP must be inherited by physical correlation functions in the scaling limit. A local lattice operator $O_{\vec r}$ admits a long-distance expansion of the form $O_{\vec r}\sim\sum_a c_a e^{\i\vec Q_a\cdot\vec r}\phi_a(\vec r)$, where $\phi_a$ are continuum scaling fields, $\vec Q_a$ are their associated crystal momenta, and $c_a$ are nonuniversal coefficients. Smearing these fields over regions strictly on one side of the reflection plane gives continuum operators $A_a$, which we assume can be obtained as scaling limits of appropriately normalized lattice operators $A_{a,\ell}$, with $\ell$ the coarse-graining length scale. We assume that the infrared theory reproduces the microscopic symmetry transformations of these fields and that the reflected two-point functions of $A_{a,\ell}$ converge to those of $A_a$ as $\ell\to\infty$.

Applying RP before taking
the scaling limit therefore gives
\begin{equation}
\mathsf G\succeq0,\quad \mathsf G_{ab}
=\langle\Theta_i(A_a)A_b\rangle
=\lim_{\ell\to\infty}
\langle\Theta_i(A_{a,\ell})A_{b,\ell}\rangle.
\label{eq:continuumRP}
\end{equation}
In the above, we have taken the infrared $\Theta_i$ to be the embedding of the lattice RP operator into the field theory. In the case that the microscopic $\Theta_i$ embeds into the infrared as the infrared time reversal and reflection, then Eq.~\eqref{eq:continuumRP} is exactly the statement of field-theoretic reflection positivity.
In general, this may not be true, as $\Theta_i$ in the infrared can involve other emergent symmetries.

Now, we can apply
Eq.~\eqref{eq:continuumRP} 
to the universal form of correlation functions in the infrared (IR).
For a Hermitian scalar primary $\phi$ and Hermitian density $\rho=j^0$ of a conserved current primary in a unitary $(2+1)$-dimensional CFT,
\begin{equation}
\langle\phi(\vec r)\phi(0)\rangle_c
=C_\phi/r^{2\Delta_\phi},\quad
\langle\rho(\vec r)\rho(0)\rangle_c
=- C_J/r^4,
\label{eq:IRsigns}
\end{equation}
with $C_\phi,C_J>0$~\cite{simmonsduffin_arxiv_2016}. In fact, the signs of these correlators hold more generally in any unitary Lorentz-invariant theory.

Placing the continuum reflection plane at $x=0$, we consider a Hermitian field satisfying $\Theta_x(O(\vec r))=\eta_O O(R_x\vec r)$, with $\eta_O=\pm1$. Applying Eq.~\eqref{eq:continuumRP} to $O(\vec r)-\langle O(\vec r)\rangle$ at $\vec r=(x,0)$, with $x>0$, gives $\eta_O\langle O(-x,0)O(x,0)\rangle_c\geq0$. Together with Eq.~\eqref{eq:IRsigns}, this implies the selection rules
\begin{equation}
\eta_\phi=+1,\qquad \eta_\rho=-1.
\label{eq:IRparities}
\end{equation}
More generally, if $\Theta_x$ mixes several fields, we can diagonalize its action and, using $\Theta_x^2=1$, conclude that every eigenvalue must be $+1$ in a scalar multiplet and $-1$ in a density multiplet. Analogous selection rules hold for $\Theta_y$.

An immediate consequence of Eq.~\eqref{eq:IRparities} is a restriction on the crystal momenta $Q_i$ of scaling fields. Consider RP operations $\Theta_i$ and $\Theta_i'$ about neighboring bond-centered planes, which coincide in the scaling limit. From Eq.~\eqref{eq:IRparities}, $\Theta_i'\Theta_i=1$ on scalar and conserved-density multiplets. Since $\Theta_i'\Theta_i=T_i^2$, with $T_i$ a unit translation, we find $e^{2\i Q_i}=1$, i.e. $Q_i\in \pi\mathbb{Z}$. Moreover, in terms of the more conventional site-centered reflection $P_i:r_i\mapsto-r_i$, we have $\Theta_i=T_iP_i\mathcal T$, and Eq.~\eqref{eq:IRparities} gives
\begin{equation}
e^{\i Q_i}\eta_{P_i}\eta_{\mathcal T}=
\begin{cases}
+1,&\text{scalar},\\
-1,&\text{conserved-current density}
\end{cases}
\label{eq:IRselection}
\end{equation}
for fields with definite $P_i$ and $\mathcal{T}$ parities $\eta_{P_i}$ and $\eta_{\mathcal T}$ ($i=x,y$).

\paragraph*{\textbf{Obstruction to the conventional
$U(1)$ Dirac spin liquid}.}
Consider the conventional square lattice staggered-flux Dirac spin liquid; this is a strongly interacting, gapless spin liquid state whose low energy theory is given by the QED$_3$ fixed point, composed of $N_f=4$ flavors of fractionalized Dirac ``spinons'' coupled to an emergent gauge field $a$~\cite{Hermele2004,Hermele2005}. The QED$_3$ has a topological $U(1)_{\mathrm{top}}$ monopole symmetry with current and charge
\begin{equation}
j^\mu_{\mathrm{top}}
=\frac{1}{2\pi}\epsilon^{\mu\nu\lambda}
\partial_\nu a_\lambda,
\qquad
\rho_{\mathrm{top}}=\frac{B}{2\pi},
\end{equation}
respectively.
The monopole transformations in
Ref.~\cite{Song2020}, Table~II, imply
\begin{equation}
\begin{array}{c|cccc}
 &T_x&P_x&\mathcal T&\Theta_x\\ \hline
\rho_{\mathrm{top}}&-&-&+&+
\end{array}.
\label{eq:DSLtopologicalsigns}
\end{equation}
Thus $\rho_{\mathrm{top}}$ is even under $\Theta_x$, whereas Eq.~\eqref{eq:IRparities} requires it to be odd. Explicitly, for some $C_{\mathrm{top}}>0$,
\begin{equation}
\langle\rho_{\mathrm{top}}(x,0)
\Theta_x(\rho_{\mathrm{top}}(x,0))\rangle
=-C_{\mathrm{top}}/(2x)^4<0,
\label{eq:DSLnegative}
\end{equation}
contradicting Eq.~\eqref{eq:continuumRP}. Assuming that $\rho_{\mathrm{top}}$ arises as a scaling limit of local spin operators, the conventional staggered-flux Dirac spin liquid is therefore incompatible with RP.

However, we note that the RP argument is actually more powerful than the familiar instability of the square lattice Dirac spin liquid to a relevant monopole \cite{Song2019,zhang_scipost_2025}. In that case, one can tune the monopole fugacity to return to the QED$_3$ critical point, but doing so does not change the reflection parity of $\rho_{\mathrm{top}}$. Thus, even the fine-tuned QED$_3$ critical point of the staggered-flux ansatz is incompatible with the RP constraints, so if a Dirac spin liquid is to be realized in the reflection positive regime of the $J_1$--$J_2$ model, it must involve a different embedding of the microscopic symmetries and cannot be continuously connected to the staggered-flux state (such a state may require $N_f>4$). We remark that for the square-lattice magnet, stable $N_f=4$ Dirac spin liquids compatible with lattice anomalies were exhaustively found in~\cite{ye_scipost_2022}, and all of them violate RP due to the presence of RP-even conserved-current densities, so no stable $N_f=4$ Dirac spin liquid can be realized in the \JJ model for $g\le 1/2$.
\par

\paragraph*{\textbf{Gapless $\mathbb Z_2$ Dirac spin
liquids}.} We next consider the gapless $Z2Azz13$ spin liquid \cite{wen_prb_2002,shackleton2021deconfined,shackleton_jhep_2022,maity_arxiv_2026}, whose low-energy excitations are Dirac spinons with asymptotically vanishing interactions, while the gauge and Higgs sectors remain gapped. This ansatz is proximate to the staggered-flux Dirac spin liquid through tuning a Higgs transition, and it has been proposed for the square-lattice \JJ antiferromagnet in numerical studies \cite{Hu2013,JinTuZhang2025}. Let $\psi_\nu(\vec r)$ denote the continuum spinon field near Dirac node $\nu$, and $n_\nu=:\!\psi_\nu^\dagger\psi_\nu\!:$ its density. The RP operation $\Theta_x$ exchanges distinct valleys $\nu$ and $\bar\nu$, with
\begin{equation}
\Theta_x(n_\nu(\vec r))=-n_{\bar\nu}(R_x\vec r).
\label{eq:Z2valleyaction}
\end{equation}
This follows from the spinon symmetry transformations given in Ref.~\cite{shackleton_jhep_2022} (see End Matter). As local, $\mathbb Z_2$-gauge-invariant fields, the $n_\nu$ are naturally expected to belong to the infrared scaling-operator algebra of the microscopic spin system. We assume this operator correspondence in what follows.

The Dirac cones of the $Z2Azz13$ state are generically anisotropic, as exemplified by the variational ansatz of Ref.~\cite{JinTuZhang2025}. We first show that RP of the long-wavelength spin correlations rules out anisotropic Dirac cones. Next, applying RP to the densities $n_\nu$ rules out even the isotropic case.
\par 

Let $\rho^z=\sum_{\nu}n_{\nu}/2$ denote the continuum spin density describing fluctuations near $\vec q=0$. Placing the continuum reflection plane at $x=0$, Eq.~\eqref{eq:Z2valleyaction} gives $\Theta_x(\rho^z(x,y))=-\rho^z(-x,y)$. For separation $d>0$ along $\hat x$ and momentum $p$ along $\hat y$, define
\begin{equation}
F(d,p)=-\int_{-\infty}^{\infty}\d y\,
e^{\i py}\langle\rho^z(d,y)\rho^z(0,0)\rangle_c.
\label{eq:spinreflectionkernel}
\end{equation}
Applying RP to the Fourier components $A_j=L^{-1/2}\int_{-L/2}^{L/2}\d y\,e^{\i py}\rho^z(x_j,y)$, with $x_j>0$, and taking $L\to\infty$, we obtain $\mathsf G\succeq0$, where $\mathsf G_{ij}=F(x_i+x_j,p)$. Taking a diagonal entry with $x_i=d/2$ gives $F(d,p)\geq0$. 

In the $Z2Azz13$ ansatz, the principal axes of the Dirac cones lie along the lattice diagonals, with velocities $v_\parallel,v_\perp>0$. Reflection exchanges the two cone orientations, which contribute equally to the spin correlations. Assuming that these independent Dirac cones account for the leading long-wavelength spin correlations, we obtain (see End Matter)
\begin{equation}
\frac{F(d,p)}{F(d,0)}=(1+\kappa |p|d)e^{-\kappa|p|d}
\cos(\sqrt{1-\kappa^2}\,pd),
\label{eq:GaussianSpinRatio}
\end{equation}
where $\kappa=2v_\parallel v_\perp/(v_\parallel^2+v_\perp^2)$. The cosine has a simple spatial origin. At fixed $d$, the two cone orientations produce spin correlation profiles shifted in opposite directions along the reflection plane. Their corresponding Fourier phase factors combine to give the cosine in Eq.~\eqref{eq:GaussianSpinRatio}.

For $v_\parallel\neq v_\perp$ ($\kappa<1$), the cosine becomes negative at some $pd$, while the remaining factors are positive, contradicting RP. At fixed $pd$, this violation persists as $d\to\infty$ and $|p|\to0$, so subleading corrections to the spin correlations cannot restore positivity. Thus, RP requires $v_\parallel=v_\perp$ for this ansatz. However, this does not exclude an isotropic state~\cite{shackleton_jhep_2022}. 
\par 

To rule out the isotropic case, we turn back to the valley densities. Since spinons at distinct Dirac nodes are independent in the infrared theory, $\langle n_\nu(\vec r)n_{\bar\nu}(\vec r')\rangle=0$ for $\nu\neq\bar\nu$. For $\vec r=(x,y)$ with $x>0$, we obtain (see End Matter)
\begin{equation}
\langle n_\nu(R_x\vec r)n_\nu(\vec r)\rangle
=\langle n_{\bar\nu}(R_x\vec r)n_{\bar\nu}(\vec r)\rangle
=-a(\vec r),
\end{equation}
where $a(\vec r)=1/[8\pi^2(2x)^4]>0$ for isotropic Dirac cones. Using Eq.~\eqref{eq:Z2valleyaction}, the correlation matrix for $n_\nu$ and $n_{\bar\nu}$ is
\begin{equation}
\mathsf G=
\begin{pmatrix}
0&a(\vec r)\\
a(\vec r)&0
\end{pmatrix},
\label{eq:Z2Gram}
\end{equation}
which has a negative eigenvalue $-a(\vec r)$, violating Eq.~\eqref{eq:continuumRP}. Equivalently, the bilinear
\begin{equation}
\mathcal B_-=(n_\nu-n_{\bar\nu})/\sqrt{2}
\end{equation}
is even under $\Theta_x$ but has a negative autocorrelation between reflected points, $\langle\Theta_x(\mathcal B_-(\vec r))\mathcal B_-(\vec r)\rangle=-a(\vec r)<0$. Thus, even in the isotropic limit, the $Z2Azz13$ infrared theory is incompatible with RP. We therefore rule out the conventional $Z2Azz13$ spin liquid in the \JJ model for $g\leq1/2$. Remarkably, the preceding arguments also rule out the standard mean-field realizations of the seven other $\mathbb Z_2$ nodal spin liquids proximate to the staggered-flux state~\cite{shackleton_jhep_2022}. In each case, density correlations violate RP.

\paragraph*{\textbf{Deconfined quantum criticality}.}
The conventional deconfined quantum critical point (DQCP)
provides a contrasting example
\cite{Senthil2004Science,Senthil2004PRB,wang_prx_2017} compatible with RP constraints.
Denote the slowly varying lattice fields by
\begin{equation}
\begin{aligned}
\vec N&\sim(-1)^{x+y}\vec S_{x,y},\\
\mathcal D_x&\sim(-1)^x
\vec S_{x,y}\cdot\vec S_{x+1,y},\\
\mathcal D_y&\sim(-1)^y
\vec S_{x,y}\cdot\vec S_{x,y+1}.
\end{aligned}
\end{equation}
Here $\mathcal D_{x,y}$ are columnar VBS
fields, distinct from the staggered-VBS
order parameters excluded previously.
All five components of $n^A=(\vec N,\mathcal D_x,\mathcal D_y)$ are even under both $\Theta_x$ and $\Theta_y$, as required by RP for scalar primary fields.

If these fields form an emergent $SO(5)$ vector, as proposed at the DQCP, the generators $\mathcal Q^{AB}$ of $SO(5)$ rotations satisfy
\begin{equation} [\mathcal Q^{AB},n^C] =\mathrm i(\delta^{AC}n^B-\delta^{BC}n^A). \end{equation} 
Applying the antiunitary operation $\Theta_i$ to this commutator leaves the fields $n^A$ even but reverses the sign of $\mathrm i$. It follows that the generators transform as $\Theta_i(\mathcal Q^{AB})=-\mathcal Q^{AB}$, and their corresponding densities are also odd under $\Theta_i$, as required by Eq.~\eqref{eq:IRparities}.

In particular, the subgroup of $SO(5)$ that rotates the two VBS components into one another corresponds to the topological $U(1)$ symmetry of the noncompact $\mathrm{CP}^1$ theory. The complex VBS field $\mathcal V=\mathcal D_x+\mathrm i\mathcal D_y$, identified with the monopole operator, carries unit charge under this symmetry. Since $\Theta_i$ is antiunitary and both VBS components are even, $\Theta_i(\mathcal V(\vec r))=\mathcal V^\dagger(R_i\vec r)$. The monopole is therefore exchanged with the antimonopole, and the topological charge density is odd under $\Theta_i$, in contrast to that of the conventional DSL [Eq.~\eqref{eq:DSLtopologicalsigns}].

These constraints therefore do not exclude the conventional DQCP: its order parameters and emergent current densities have the required parities under RP. Deconfined quantum criticality, whether truly critical or pseudocritical, remains a plausible interpretation of the transition out of N\'eel order \cite{WangSandvik2018,Liu2022,QianQin2024,
ZhangHaegemanHe2026}.
\par
\paragraph*{\textbf{Discussion}.}
Reflection positivity provides a rare nonperturbative route from a frustrated microscopic Hamiltonian to restrictions on its possible lattice orders and infrared phases. For the square-lattice spin-$1/2$ \JJ model with $0\leq J_2/J_1\leq 1/2$, reflection positivity constrains magnetic order, the structure of correlation functions, and the symmetry assignments of emergent fields. Under standard physical assumptions, these constraints exclude the conventional staggered-flux Dirac spin liquid and the gapless $Z2Azz13$ spin liquid. Notably, RP can in some cases impose stronger constraints than ordinary symmetry compatibility or even 't Hooft anomaly matching: a continuum theory may satisfy both of these requirements yet predict correlation functions that violate RP. The conventional N\'eel--VBS fields and currents are consistent with RP, leaving deconfined quantum criticality a viable scenario for the transition out of the N\'eel phase. Given that RP rules out leading candidates for an intermediate gapless spin liquid, our work also suggests the possibility of a different spin liquid realization than those previously considered or a scenario in which N\'eel order persists up to $g=1/2$ without an intervening gapless phase~\cite{QianQin2024}.
\par 
Our microscopic RP constraints also provide finite-size checks for numerical studies of the \JJ model, e.g. with neural quantum states or tensor networks on square or cylindrical geometries. Furthermore, enforcing RP in variational wavefunctions may guide the development of improved ansatzes.
\par 
The regime $0\leq g\leq 1/2$ marks the extent for which RP holds at all $\beta$, but RP may still hold in the ground state (or low temperatures) for a small interval beyond $g=1/2$. However, establishing this requires further study. Nevertheless, combining our results with phase continuity has implications beyond this coupling regime. A phase characterized by an RP-incompatible infrared theory cannot extend continuously into the $g\leq1/2$ region while retaining the same infrared theory and symmetry assignments. For example, a stable realization of an RP-obstructed spin liquid at stronger frustration must be separated from the $g\le 1/2$ region by a phase transition. Moreover, though RP is a sharp condition, adiabaticity allows us to rule out RP-violating infrared phases in a neighborhood of $g=1/2$, including in the presence of RP-violating perturbations (such as higher order couplings $J_3$, $J_4$, $\dots$).

The applicability of the RP condition extends well beyond the \JJ Hamiltonian. A particularly relevant example is the $J$--$Q$ model~\cite{sandvik_prl_2007}, which has played a central role in numerical studies of the DQCP. Adding the plaquette interaction
\begin{equation}
    -Q\sum_{\square}(P_{ab}P_{dc}+P_{ad}P_{bc}),\quad P_{ij}=1/4-\bm S_i\cdot\bm S_j,
\end{equation} 
preserves RP provided $Q\geq0$ and $J_1+Q/2\geq2|J_2|$, which includes the entire standard antiferromagnetic $J$--$Q$ family.
The existence of reflection-positive regimes on other lattices, including honeycomb and checkerboard~\cite{LiebSchupp1999,Wojtkiewicz2005,tanaka_prb_2016}, opens the possibility of obtaining analogous constraints on their infrared phases. We hope this work and these extensions can inspire a broader program of using reflection positivity to distinguish emergent theories that conventional nonperturbative methods alone cannot distinguish.
\par
\paragraph*{\textbf{Acknowledgements}.} We thank Leon Balents, Hart Goldman, and Tarun Grover for helpful discussions. We acknowledge the use of AI to assist with parts of the mathematical proofs, searching the literature, and drafting early versions and figures. The authors take full responsibility for the manuscript’s content,
results, and conclusions.
YZ is supported in part by a grant from the Department of Energy (DE-SC0026112) under the Early Career Research Program awarded to Prof. Debanjan Chowdhury.
NP acknowledges funding provided by the Institute for Quantum Information and Matter, an NSF Physics Frontiers Center (NSF Grant PHY-2317110).
\bibliography{bib}

\appendix

\section{END MATTER}

\paragraph*{\textbf{Derivation of Eq.~\eqref{eq:RP}.}} We provide a compact derivation complementing Ref.~\cite{jaffe_comm_2016} showing that $c\succeq 0$ is sufficient for RP. Assume Eq.~\eqref{eq:decomp} holds with $c\succeq 0$. For either of $\Theta=\Theta_{x,y}$, we can diagonalize the real Hermitian matrix $c$ to write $H_{\mathrm{LR}} = -\sum_a c_a C_a \Theta(C_a)$, with $c_a\geq 0$. Then a Trotter expansion yields
\begin{equation}
e^{-\beta H}=\lim_{n\to\infty}\left[
e^{-\beta H_L/n}\Theta(e^{-\beta H_L/n})
\prod_a e^{\beta c_a C_a\Theta(C_a)/n}
\right]^n
\label{eq:boltzmann}
\end{equation}
Expanding $e^{\beta c_a C_a\Theta(C_a)/n}
=\sum_{m=0}^\infty\frac{(\beta c_a/n)^m}{m!}
C_a^m\Theta(C_a^m),$ we obtain a sum of terms of the form $B\Theta(B)$ with nonnegative coefficients, with each $B$ is supported on R. Since operators on opposite halves commute, we also have $B\Theta(B)D\Theta(D)=(BD)\Theta(BD)$. Thus $e^{-\beta H}$ is a limit of nonnegative linear combinations of operators $B\Theta(B)$. Now let $A,B$ be operators supported on R. By antilinearity, $\operatorname{Tr}_\mathrm{L}\Theta(A)=\overline{\operatorname{Tr}_\mathrm{R} A}$ and $\operatorname{Tr}[A\Theta(A)B\Theta(B)] =\operatorname{Tr}_\mathrm{R}(AB)\operatorname{Tr}_\mathrm{L}[\Theta(AB)]
=|\operatorname{Tr}_\mathrm{R}(AB)|^2\geq 0$. Evaluating $\langle A\Theta(A)\rangle_\beta$ using Eq.~\eqref{eq:boltzmann} and dividing by $Z(\beta) = \Tr e^{-\beta H}\geq 0$, Eq.~\eqref{eq:RP} follows, for any $\beta\geq 0$. We remark that $c\succeq0$ is also a necessary condition for RP if one assumes RP holds for sufficiently high temperatures~\cite{jaffe_comm_2016}.

\par 
\paragraph*{\textbf{Derivation of Eq.~\eqref{eq:momentumdifference}.}} Since $O_x(q_y)$ is supported on a single column, we may apply RP to $A_O=\sum_xv_x^*O_{-x}^\dagger(q_y)$ with arbitrary $v_x$. For two momenta $0\leq q_x<q_x'\leq\pi$, we define the coefficients via $\sum_xv_xz^x:=f(z)=\prod_{0\leq k_x\leq\pi;\,k_x\neq q_x,q_x'}(z-e^{\i k_x})$. Since $\Theta_x(A_O)=\eta\sum_xv_xO_{1+x}(q_y)$, we have
\begin{equation}
\eta\langle A_O\Theta_x(A_O)\rangle_\beta
=L^{-1}\sum_{k_x}S_O(k_x,q_y)w(e^{-\i k_x}),
\end{equation}
where $w(z)=zf(z)\overline{f(\bar z)}$. Writing $w_{k_x}=w(e^{-\i k_x})$, we have $w_{k_x}=0$ except at $k_x=\pm q_x,\pm q_x'$. Averaging over the $L$th roots of unity and using $|v_0|=|v_{L/2-1}|=1$, we obtain $L^{-1}\sum_{k_x}w_{k_x}=0$ and $L^{-1}\sum_{k_x}w_{k_x}\cos k_x=1$. Let $W=L^{-1}\sum_{k_x\in\{\pm q_x\}}w_{k_x}$ and $W'=L^{-1}\sum_{k_x\in\{\pm q_x'\}}w_{k_x}$. The two identities reduce to $W+W'=0$ and $W\cos q_x+W'\cos q_x'=1$. Hence $W=-W'=1/(\cos q_x-\cos q_x')$. Finally, invariance under $\Theta_x$ and commutativity of operators on distinct columns imply $S_O(k_x,q_y)=S_O(-k_x,q_y)$. Thus $\eta\langle A_O\Theta_x(A_O)\rangle_\beta=WS_O(q_x,q_y)+W'S_O(q_x',q_y)$, establishing Eq.~\eqref{eq:momentumdifference}.

\paragraph*{\textbf{Constraints on magnetic order.}} For a given momentum $\vec q$, denote the number of momenta in $[|q_\alpha|,\pi]$ by $n_\alpha=1+L(\pi-|q_\alpha|)/(2\pi)$. By Eq.~\eqref{eq:spinmonotonicity} and Parseval's identity,
\begin{equation}
n_xn_y S_\mathrm{spin}(\vec q)
\leq\sum_{\vec k\geq (|q_x|,|q_y|)}
S_\mathrm{spin}(\vec k)
\leq\sum_{\vec k}S_\mathrm{spin}(\vec k)
=\frac{3L^2}{4}
\end{equation}
where $\vec a\geq \vec b$ means $a_i \geq b_i$ for $i=x,y$. Using $\langle|\vec M(\vec q)|^2\rangle_\beta=S_\mathrm{spin}(\vec q)/L^2$ gives Eq.~\eqref{eq:magneticbound} for $\vec q$ in the discrete Brillouin zone. To rule out incommensurate $\vec q$, a further step is needed. Applying monotonicity in $q_x$ and summing over $q_y$, we obtain $n_x\sum_{q_y}S_\mathrm{spin}(q_x,q_y)
\leq\sum_{\vec k}S_\mathrm{spin}(\vec k)
=3L^2/4.$ Consider an interval $I\subset[-\pi+\delta,\pi-\delta]$ of width $\epsilon$ ($\delta>0$). Since $n_x\geq1+L\delta/(2\pi)$ for $q_x\in I$, we have
\begin{equation}
\sum_{q_x\in I,q_y}\langle|\vec M(\vec q)|^2\rangle_\beta
\leq\frac{3}{4}\frac{2\pi+L\epsilon}{2\pi+L\delta}
\xrightarrow{L\to\infty}\frac{3\epsilon}{4\delta} \xrightarrow{\epsilon\to0} 0
\end{equation}
Repeating the argument for $q_y$ establishes that $(\pi,\pi)$ is the only permitted magnetic Bragg wavevector under RP.

\paragraph*{\textbf{Analyticity of the spin structure factor.}} We begin with a 1d warmup. Consider $C(n)=\langle S_0^a S_n^a\rangle_\beta$ in a 1d translation-invariant spin chain with RP in the thermodynamic limit. Applying RP to $A=\sum_{i\geq0}v_i S_{-i}^a$ gives
\begin{equation}
\langle A\Theta(A)\rangle_\beta =-\sum_{ij}v_i v_j^* C(1+i+j)\geq0,
\end{equation}
and hence the Hankel matrix $\mathsf{C}_{ij}=-C(1+i+j)$ satisfies $\mathsf{C}\succeq 0$. Since $C(n)$ is bounded, the Hamburger moment theorem~\cite[Prop.~3.2]{FrohlichIsraelLiebSimon1978} then gives $C(n)=-\int_{-1}^{1}t^{n-1}\,\d\mu(t)$ for $n\geq1$, where $\mu$ is a finite nonnegative measure. Using $C(-n)=C(n)$, the structure factor is $S(q)=C(0)+2\sum_{n\geq1}C(n)\cos(nq)$. Inserting the moment representation and summing over $n$ gives
\begin{equation}
S(q)=C(0)-2\int_{-1}^{1}
\frac{\cos q-t}{(t-\cos q)^2+\sin^2q}\,\d\mu(t).
\label{eq:momentstructure}
\end{equation}
For any $q\not\in \pi \mathbb{Z}$, the denominator is bounded away from zero uniformly in $t$. Consequently, the integrand admits a power series in a neighborhood of $q$ that converges uniformly in $t$. Since $\mu$ is finite, we may integrate term by term, establishing analyticity of $S(q)$.

\par
We now turn to 2d. For finitely supported coefficients $f_y$, define $X_n=\sum_y f_y S^a_{n,y}$ and $C_f(n)=\langle X_0^\dagger X_n\rangle_\beta$. The same argument as above gives $[-C_f(1+i+j)]_{ij}\succeq0$. Define the spin structure factor measure $\sigma$ via $\langle S^a_{0,0}S^a_{n,m}\rangle_\beta=\int e^{-\i(nq_x+mq_y)}\d\sigma(q_x,q_y)$. We write $\d\sigma(q_x,q_y)=\d\sigma(q_x|q_y)\d\sigma_y(q_y)$, where $\d\sigma_y(q_y):=\int\d\sigma(q_x,q_y)$ and $\int\d\sigma(q_x|q_y)=1$. Define $c_n(q_y)=\int e^{-\i nq_x}\d\sigma(q_x|q_y)$ and $\hat f(q_y)=\sum_y f_y e^{-\i q_yy}$. Inserting the Fourier representation of the spin correlations into $C_f(n)$ gives $C_f(n)=\int|\hat f(q_y)|^2c_n(q_y)\d\sigma_y(q_y)$. Thus RP implies
\begin{equation}
-\int|\hat f(q_y)|^2\sum_{ij}v_i^*v_j c_{1+i+j}(q_y)\d\sigma_y(q_y)\geq0
\end{equation}
for arbitrary $v_i,f_y$, and since trigonometric polynomials are dense, we can choose $|\hat f(q_y)|^2$ to approximate the indicator function of any momentum region. The integrand must therefore be nonnegative almost everywhere, implying $[-c_{1+i+j}(q_y)]_{ij}\succeq0$ for almost every $q_y$. The Hamburger moment theorem again gives $c_n(q_y)=-\int_{-1}^1t^{n-1}\d\mu_{q_y}(t)$ for $n\geq 1$ for a finite nonnegative measure $\mu_{q_y}$.
\par
The marginal $\sigma_y$ is the Fourier transform of the correlation function $\langle S^a_{0,0}S^a_{0,n}\rangle_\beta$, and hence by the 1d argument applied along $y$, $\d\sigma_y(q_y)=m_y(q_y)\d q_y/(2\pi)$, where $m_y(q_y)$ is analytic for $q_y\notin\pi\mathbb Z$. Applying Eq.~\eqref{eq:momentstructure}, we obtain
\begin{equation}
S_a(\vec q)=m_y(q_y)\left[1-2\int_{-1}^1
\frac{(\cos q_x-t) \, \d\mu_{q_y}(t)}{(t-\cos q_x)^2+\sin^2q_x}
\right]
\end{equation}
for $q_x,q_y\notin\pi\mathbb Z$. Since $\int_{-1}^1\d\mu_{q_y}\leq1$ and $m_y(q_y)$ is analytic away from $\pi\mathbb Z$, the same argument as in 1d establishes analyticity in $q_x$, uniformly in any closed interval of $q_y$ avoiding $\pi\mathbb Z$. Interchanging $x$ and $y$ gives the analogous result for $q_y$. Joint analyticity then follows from Bernstein's theorem~\cite{akhiezer_rms_1973}. Thus $S_\mathrm{spin}(\vec q)$ is analytic wherever $q_x,q_y\notin\pi\mathbb Z$.

\paragraph*{\textbf{$\mathbb{Z}_2$ spin liquid valley densities and spin correlations}.}
Following Ref.~\cite{shackleton_jhep_2022}, we write $\psi_r=(f_{r\uparrow},f_{r\downarrow}^\dagger)^{\mathsf T}$, where $r=(x,y)$. Time reversal acts as $\mathcal T_0\psi_r=(\psi_r^\dagger)^{\mathsf T}$, sending $S^z$ to $-S^z$ and $S^+$ to $-S^-$. For the $Z2Azz13$ ansatz, the accompanying gauge transformations are $W_{\mathcal T}=\mathrm i\tau^z$, $W_{P_x}(r)=(-1)^{x+y}\mathrm i\tau^z$, and $W_{T_x}=W_{T_y}=\mathbf1$, where $\tau^z$ acts on the two components of $\psi_r$. Combining reflection and time reversal gives
\begin{equation}
P_x\mathcal T:\quad
\psi_r\longmapsto
(-1)^{x+y}(\psi_{P_xr}^\dagger)^{\mathsf T}.
\end{equation}
For $\psi_k=\sum_r e^{-\mathrm ik\cdot r}\psi_r$, antiunitarity conjugates the Fourier coefficient and $(-1)^{x+y}$ shifts momentum by $(\pi,\pi)$, giving $(k_x,k_y)\longmapsto(\pi-k_x,\pi+k_y)\pmod{2\pi}$. This transformation exchanges the nodes $\nu$ and $\bar\nu$. The exchange of creation and annihilation operators reverses the sign of the normal-ordered density, yielding $\Theta_x(n_\nu(\vec r))=-n_{\bar\nu}(R_x\vec r)$.

To determine the sign of the correlation function of $n$, consider a Dirac cone with Hamiltonian $h(\vec k)=\vec\sigma\cdot V\vec k$, where $V$ is a real invertible $2\times2$ matrix. The occupied-band projector $P_-(\vec k)=(1-h(\vec k)/|V\vec k|)/2$ has Fourier transform
\begin{equation}
P_-(\vec r)=
-\frac{\mathrm i\,\vec\sigma\cdot\vec s}
{4\pi|\det V|\,|\vec s|^3}
\end{equation}
for $\vec r\neq0$, where $\vec s=V^{-\mathsf T}\vec r$. By Wick's theorem,
\begin{align}
\langle n(\vec r)n(0)\rangle_c
&=-\operatorname{tr}[P_-(\vec r)P_-(-\vec r)]\nonumber\\
&=-\frac{1}{8\pi^2|\det V|^2
(\vec r^{\,\mathsf T}\mathsf g\vec r)^2},
\end{align}
where $\mathsf g=(V^{\mathsf T}V)^{-1}$. In the isotropic limit, $\langle n(\vec r)n(0)\rangle_c=-1/(8\pi^2|\vec r|^4)$, yielding Eq.~\eqref{eq:Z2Gram}.

For independent Dirac cones, the density
contractions derived above give the leading
Since $\rho^z=\sum_\nu n_\nu/2$ and the Dirac cones are independent, the above calculation gives
\begin{equation}
-\langle\rho^z(\vec r)\rho^z(0)\rangle_c
=\sum_\nu
\frac{A_\nu}{(\vec r^{\,\mathsf T}\mathsf g_\nu\vec r)^2},
\label{eq:GaussianSpinKernel}
\end{equation}
where $\mathsf g_\nu=(V_\nu^{\mathsf T}V_\nu)^{-1}$ and $A_\nu=1/(32\pi^2|\det V_\nu|^2)>0$. For the $Z2Azz13$ ansatz, the principal axes of the Dirac cones lie along the square-lattice diagonals. Spatial reflection interchanges these directions, yielding two sets of cones with interchanged principal velocities. Their metrics are
\begin{equation}
\mathsf g_\pm=
\begin{pmatrix}
a&\pm c\\
\pm c&a
\end{pmatrix},
\end{equation}
where $a=(v_\parallel^{-2}+v_\perp^{-2})/2$ and $c=(v_\parallel^{-2}-v_\perp^{-2})/2$. By reflection symmetry, the two sets have equal total amplitudes $A_+=A_-=A$. The amplitude $A$ may include the
multiplicity of equivalent cones with
the same orientation. The two contributions to $F$ are
\begin{equation}
F_\pm(d,p)
=
A\int_{-\infty}^{\infty}
\frac{e^{\mathrm ipy}\,\mathrm dy}
{(ad^2\pm2cdy+ay^2)^2}.
\end{equation}
Completing the square in the denominator gives $a(y\pm cd/a)^2+a\kappa^2d^2$, where $\kappa=\sqrt{1-c^2/a^2}$. Shifting the integration variable and summing the two contributions, we obtain
\begin{equation}
\frac{F(d,p)}{F(d,0)}
=(1+\kappa d|p|)e^{-\kappa d|p|}
\cos(cpd/a).
\end{equation}
Substituting $\kappa=2v_\parallel v_\perp/(v_\parallel^2+v_\perp^2)$ yields Eq.~\eqref{eq:GaussianSpinRatio}. As noted in the main text, the negative sign from the cosine is not a short distance artifact. Thus the violation persists at large separations and long wavelengths, where the assumed continuum response applies. We also observe for weak anisotropy $c$, the negative amplitude is exponentially weak in the inverse anisotropy, so the contradiction may require very large distances to become visible.
\end{document}